\documentclass[reprint,superscriptaddress,nofootinbib,twocolumn,amsmath,amssymb,pra]{revtex4-2}

\usepackage{float}
\usepackage{graphicx}
\usepackage{dcolumn}
\usepackage{physics}
\usepackage{bm}
\usepackage{hyperref}
\usepackage{color}
\usepackage{xcolor}
\usepackage{siunitx}
\usepackage{times}
\usepackage{stmaryrd}
\usepackage[normalem]{ulem}

\begin{document}

\title{Interaction of a single atom in free space with a quantum pulse of light}

\author{Adrien Gavalda}\email{adrien.gavalda@pasqal.fr}
\affiliation{Universit\'e Paris-Saclay, Institut d'Optique Graduate School, CNRS, 
Laboratoire Charles Fabry, 91127, Palaiseau, France}
\affiliation{PASQAL SAS, 24 rue Emile Baudot, 91120 Palaiseau, France}
\author{Guillaume Tremblier}
\author{Martin Poitrinal}
\author{Igor Ferrier-Barbut}
\author{Antoine Browaeys}

\affiliation{Universit\'e Paris-Saclay, Institut d'Optique Graduate School, CNRS, 
Laboratoire Charles Fabry, 91127, Palaiseau, France}


\begin{abstract}
We provide a theoretical framework to calculate the interaction between a two-level atom in free space and a pulse of light in an arbitrary quantum state and spatio-temporal mode.
To do so, we use the virtual cavity technique introduced by Kiilerich and M{\o}lmer [Phys. Rev. Lett. \textbf{123}, 123604 (2019)] for an atom coupled to a 1D directional waveguide and apply it to the spatially multimode situation characteristic of the free-space case. 
We start by expanding the free-space electric field as a discrete sum of arbitrary spatial modes, each represented as a 1D chiral continuum, and obtain the SLH triple of the atom.
We introduce virtual cavities on the modes of interest and eliminate the continua using the SLH rules to obtain the equations governing the dynamics of the (atom+light) system.
In this description, a spatial mode only enters through its coupling to the atom, given by its overlap with the atomic dipole emission pattern. 
As an example, we consider the coupling of an atom to a focused laser beam  and apply the SLH approach to interpret its  finite value and to show how to enhance it by using optical assemblies. 
Finally, we apply our formalism to the case of an atom driven by a light pulse in a coherent state. 
In particular, we calculate the state of the light emitted sideways, recovering a negative Wigner function for sufficiently large coupling. 
Our formalism can be extended to atomic ensembles, making it an efficient tool to calculate, e.g., the properties of atom-light interfaces  for applications in quantum technologies.  
\end{abstract}

\maketitle

\section{Introduction}

The interaction between light and atoms, including artificial ones, is a key component for the development of quantum technologies. 
These include the production of non-classical states of light, useful for example in photonic-based quantum computing  \cite{Knill2001,Kok2007,OBrien2009,Walschaers2021}, the storage of these states in quantum memories and their controlled retrieval \cite{Lvovsky2009,Simon2010}. 
Using many atoms, one can hope to build efficient interfaces by harnessing the collective coupling between atoms and light \cite{Hammerer2010}. 
In this context, atomic ensembles or arrays of individual laser-cooled atoms constitute promising platforms \cite{Bettle2016,Shahmoon2017,Asenjo-Garcia2019,Rui2020,Bekenstein2020,Holzinger2022,Sandberg2025,Solomons2026,douglas2026}.

In order to make predictions on collective interfaces and their action on light, we need a formalism that enables calculating the states of the output light for an arbitrary input, in a fully quantum way, and not only their correlation functions as is often done \cite{Carmichael2000,Masson2020}.
In particular, we want to compute the Wigner function of the output light, and probe its potential negativity, a crucial feature for applications in quantum technologies \cite{Mari2012,Walschaers2021}.

However, before treating the case of an atomic ensemble interacting with a free-space quantum field in an arbitrary spatio-temporal mode, we need to understand its interaction with a single emitter. 
Recently, Mølmer and coworkers introduced a powerful formalism enabling a quantum treatment of the input and output light for a quantum system coupled to a 1D chiral waveguide, introducing virtual cavities at the input and output of the 1D mode \cite{molmer-2019,Kiilerich2020,Christiansen2023,victor-molmer}.
In free space, however, an atom is not coupled to a single 1D waveguide, but to many electromagnetic modes, and, for example, a laser beam only overlaps partially with the dipolar emission mode of the atom. 
The spatial mode matching of a beam to an atom has been studied extensively \cite{vanEnk2000,sondermann2,Sondermann2015,Kurtsiefer-theory,Chin2017,Wang2011}, by introducing either an overlap integral or a scattering rate, yet without providing a general link to the quantum state of light.
In this work we generalize the approach of Mølmer {\it et al.} to the free-space case and provide such a link.

The paper is organized as follows.
In Sec.~\ref{sec:background}, we summarize the formalism introduced in Refs.~\cite{molmer-2019,Kiilerich2020,Christiansen2023,victor-molmer}  and the SLH framework \cite{Combes2017} it relies on. 
In Sec.~\ref{sec:freespace}, we derive an expansion of the field that allows us to  compute the coupling of an atom to any spatial mode. 
Equipped with this, we provide the SLH triple of a free-space atom, required to apply the virtual cavity technique. 
In Sec.~\ref{sec:coupling}, we calculate realistic values of the coupling. 
We interpret them by showing that an imperfectly coupled atom is exactly equivalent to a perfectly coupled one placed in an interferometer. 
We then provide ways to increase the coupling using optical assemblies described within the SLH framework. 
Finally, in Sec.~\ref{dynamics-equation} we apply the virtual cavity technique to arbitrary spatial modes and give three numerical examples to illustrate the versatility of the approach. 
In particular, we show that the Wigner negativity of the light emitted sideways by a driven atom is lost as soon as less than 70\% of it is collected.

\section{Background} \label{sec:background}

In this section we recall, following Refs.~\cite{molmer-2019,Kiilerich2020,Christiansen2023,victor-molmer}, 
why the theoretical treatment of the interaction of an atom with a 
traveling quantum pulse of light poses a computational challenge.
We then summarize how the virtual cavity formalism introduced in Refs.~\cite{molmer-2019,Kiilerich2020,Christiansen2023,victor-molmer} 
simplifies the problem for the case of an atom coupled to a 1D directional (chiral) continuum, and the framework it relies on. 

\subsection{Position of the problem }

The theory of waveguide QED usually considers  a two-level system (here for a two-level atom with states $\ket{g}$ and $\ket{e}$)  interacting with a pulse of quantum light traveling  in a directional 1D waveguide \cite{Roy2017,Chang2018,molmer-2019,Sheremet2023,victor-molmer,ParisMandoki2017}. 
This setting is motivated by experimental setups  where atoms are coupled to a photonic crystal \cite{Thompson2013,Lodahl2017,Grinkemeyer2025}, a nanofiber \cite{OShea2013,Petersen2014,Solano2017,Liedl2024,Su2023,Corzo2019}, quantum dots in waveguides \cite{Goban2014,Sllner2015}, or Rydberg polaritons in 1D systems \cite{Kumlin2023}. 
In this case, the Hamiltonian describing the interaction  between a single atom and the 1D continuum of electromagnetic modes of the waveguide is given,  using the rotating wave approximation (RWA), by:
\begin{equation}\label{Eq:Hcontinuum}
    \hat{H}_\text{1D} = \hbar  \int \text{d} \omega 
    \sqrt{\frac{\gamma}{2\pi}}
    \left(\hat{\sigma}^+ \hat{a}(\omega) + \hat{\sigma}^- \hat{a}^\dagger(\omega)\right) \ , 
\end{equation}
with $[\hat a(\omega),\hat a^\dagger(\omega')]=\delta(\omega-\omega')$, and $\hat\sigma^+=\ket{e}\bra{g}=(\hat\sigma^-)^\dagger$.
This interaction involves a continuous distribution of  frequencies $\omega$, each with its own Hilbert space.
The non-linearity of the two-level atom leads to a coupling between different  frequencies, rendering the problem challenging to solve.

To illustrate this difficulty, let us assume that the field initially  contains $N$ photons in a pulse with a temporal profile $u(t)$,  as done in Ref.~\cite{Baragiola2012}.
The quantum state of the field can then be written as $\ket{N} \propto    \hat{b}_u^{\dagger N} \ket{0}$, with $\hat{b}_u$ the annihilation operator of a photon in the  temporal mode $u(t)$, defined as
\begin{eqnarray}
    \hat{b}_u = \int \text{d}t\, u^*(t) \hat{a}(t)
    =\int \text{d}\omega\, u^*(\omega) \hat{a}(\omega)\ .
\end{eqnarray}
Importantly, due to the resonant nature of the  atomic dipole, the temporal mode $u(t)$  impinging on the atom is not necessarily that of the \emph{outgoing} light pulse. 
In order to describe the continuum (in time or frequency), one introduces a complete orthonormal basis of frequency (or temporal) modes 
$\{f_i(\omega) \}_{i\in\mathbb{N}}$ (where $f_0(\omega) = u(\omega)$), 
and performs a change of basis such that:
\begin{eqnarray}
        \hat{a}(\omega) = \sum_{i\in\mathbb{N}}f_i(\omega)\hat{b}_i 
\end{eqnarray}
where $\hat{b}_i$ is the annihilation operator of a photon in temporal mode $f_i(\omega)$.
The interaction Hamiltonian~\eqref{Eq:Hcontinuum} then takes the Jaynes-Cummings-like form:
\begin{eqnarray}
    \hat{H}_\text{int} = \hbar \sum_{i\in\mathbb{N}} \left( c_i\hat{\sigma}^-\hat{b}^\dagger_i + c_i^*\hat{\sigma}^+\hat{b}_i \right)
\end{eqnarray}
where $c_i = \sqrt{\gamma/2\pi}\int\text{d}\omega\, f_i^*(\omega)$.
Thus, even if  only one   temporal mode is initially populated, after interaction, other temporal modes will contain photons too. 
This makes standard numerical simulations challenging, 
since they must contain an unspecified number of Hilbert spaces, 
one for each temporal mode, each with unspecified dimensions.
Selecting the relevant modes and truncating their associated 
Hilbert spaces in photon numbers is not a trivial task 
\cite{Baragiola2012,Bouchereau}.

\subsection{The virtual cavity formalism}

\begin{figure}
\centering
  \includegraphics[width=1\columnwidth]{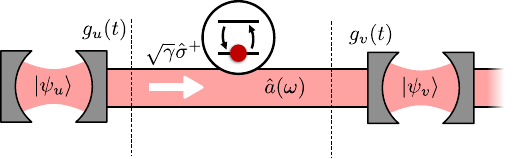}
\caption{Schematic representation of the virtual cavities used to generate and collect pulses as described by Mølmer {\it et al.} This interaction is  1D and assumes a particular form of the electric field (see text).} 
\label{molmer-cavities}
\end{figure}

In order to resolve the issue of having to deal with many Hilbert spaces, 
Mølmer {\it et al.} introduced two virtual cavities 
\cite{molmer-2019,Kiilerich2020,Christiansen2023,victor-molmer}, 
one that feeds the  desired temporal input mode, 
and one that collects a desired mode in order to determine its quantum state (see Fig.~\ref{molmer-cavities}). 
Each cavity is described by a single bosonic Fock basis space 
associated with the mode $\hat a_u$ of the incoming  pulse 
and $\hat a_v$ of the collected pulse. They are coupled to the 
1D directional continuum $\hat a(\omega)$ with strengths $g_u(t)$
and $g_v(t)$ respectively. The 1D directional continuum is eliminated using 
the SLH formalism \cite{Combes2017} which we explain in the next section. One is then left 
with a Hilbert space corresponding to the input 
pulse mode $\hat{a}_u$ (temporal profile $u(t)$), truncated to contain at most $N$ photons,  
and the Hilbert space of the output collected mode $\hat{a}_v$ (temporal profile $v(t)$) truncated to collect 
at most $M$ photons. In practice the selection of a single temporal mode in the output can be realized using homodyne detection.
This formalism focuses on the temporal modes of interest 
defined by the couplings to the virtual cavities. 
All the other temporal modes radiated by the two-level atom 
are reflected by the collection cavity, and appear as losses.

At the end of the procedure, the system of the two cavities  and two-level atom is governed by a master equation with the Hamiltonian given by \cite{molmer-2019}:
\begin{eqnarray} \label{molmer-H}
    \hat{H}(t) =  \frac{i\hbar}{2} \left(   \sqrt{\gamma}g_u(t)\hat{a}_u^\dagger \hat{\sigma}^- \right.& 
 \nonumber  \\ 
 + \sqrt{\gamma}  g_v^*(t) \hat{\sigma}^+ \hat{a}_v 
+ g_u(t) g_v^*(t) &   \hat{a}_u^\dagger \hat{a}_v 
- \text{h.c.}  \Bigr)
\end{eqnarray}
when the cavities are resonant with the atom. 
The dissipation is characterized by the jump operator:
\begin{equation} \label{molmer-L}
        \hat{L}(t) = \sqrt{\gamma} \, \hat{\sigma}^- + g_u^*(t) \hat{a}_u + g_v^*(t) \hat{a}_v.
\end{equation}
The master equation can be solved numerically for any initial state  of the input cavity up to large photon numbers.

This approach is suited for atoms coupled to a directional waveguide or a nanofiber described by a single spatial mode.  
However, in free space, the field contains many spatial modes. 
Our goal is to generalize the approach to the situation  where the atom is in free space and interacts  with a laser beam or a quantum pulse of light in a given spatial mode.

\subsection{How it works: the SLH framework}

The Hamiltonian~\eqref{molmer-H} and the jump operator~\eqref{molmer-L} result from  the elimination of the field of the waveguide the atom is coupled to, using the series rule and master equation of the SLH formalism~\cite{Combes2017,Gough2009,Gardiner1993}. 
To apply it, one must know the SLH triple of each element of the system, here the two cavities and the two-level atom. 
The $S$ element of the triple characterizes any instantaneous mapping between optical channels (e.g., a beamsplitter), $\hat{H}$ is the Hamiltonian of the internal evolution of the system, and $\hat{\mathbf{{L}}}$ is the set of jump operators $\hat L_i$ describing how it couples to the propagation channels $\hat{a}_i(\omega)$. 
Those channels are represented by their continuous bosonic operators $\hat{a}_i(\omega)$ verifying $[\hat{a}_i(\omega), \hat{a}_j^\dagger(\omega')] = \delta_{ij}\,\delta(\omega-\omega')$. 
The jump operators in $\mathbf{\hat{L}}$ are  defined by the Hamiltonian coupling the system to the continua $\hat a_i(\omega)$ which must be of the form 
\begin{eqnarray}\label{general-L}
    \hat{H}_\text{int} =  \frac{\hbar}{\sqrt{2\pi}} \sum_i \int \text{d} \omega 
    \left(\hat{L}_i^\dagger \hat{a}_i(\omega) + \hat{L}_i \hat{a}_i^\dagger(\omega)\right) \ . 
\end{eqnarray}
For example, in the  1D case, $\hat L_{u,v}=g_{u,v}^*(t)\hat a_{u,v} $ for the input and output cavities, and   $\hat{L}=\sqrt{\gamma}\hat{\sigma}^-$ for the atom coupled to the waveguide according to Eq.~\eqref{Eq:Hcontinuum}. 
The SLH framework is exact (up to the rotating wave approximation) and allows one to describe a wide variety of systems (cavities, beamsplitters, nonlinear crystals, etc.). 
It gives the rules (series, feedback reduction, etc.) to assemble multiple systems together, resulting in a single SLH triple for the total system, obeying the master equation $\dot{\hat{\rho}}=-i/\hbar[\hat{H},\hat{\rho}] + \sum_i \mathcal{L}_i[\hat{\rho}]$ with $\mathcal{L}_i[\rho]=\hat L_i\hat \rho \hat L_i^\dagger-1/2\{\hat L_i^\dagger\hat L_i,\hat \rho\}$ and where the continua have been traced out. 

\section{Atom in free space as 1D channels} \label{sec:freespace}

\subsection{Field expansion and couplings}

\begin{figure}
    \centering
    \includegraphics[width=1\columnwidth]{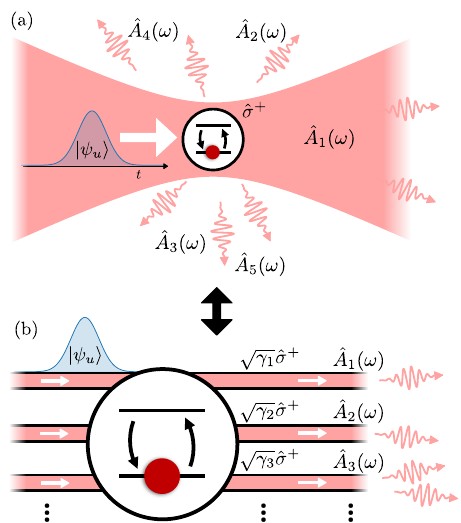}
    \caption{Schematic representation of the equivalence between (a) an  atom in free space interacting with a pulse of light with arbitrary spatial profile, and (b) an atom coupled to many waveguides representing the spatial modes.}
    \label{waveguide-problem}
\end{figure}

Generalizing the virtual cavity formalism to the case of an atom interacting with a free-space field requires finding the SLH triple describing the situation. 
We start from the atom-field interaction in the dipole approximation:  $\hat{H}_\text{int}=-\hat{\mathbf{d}} \cdot\hat{\mathbf{E}}(\mathbf{r}_0)$,  where $\mathbf{\hat{d}} = d\hat{\sigma}^+\mathbf{p}+\text{h.c.}$ with $\mathbf{p}$ the polarization vector of the dipole-allowed transition of interest and $\mathbf{r}_0$ the position of the atom. 
In free space, the expression of the  quantized electric field at an arbitrary position $\mathbf{r}$, in the plane wave basis, is \cite{steck,cohen}:
\begin{equation}
\hat{\mathbf{E}}(\mathbf{r}) = \sum_{\zeta=1,2} \int {\text{d}^3\mathbf{k}\over (2\pi)^{3/2}} \sqrt{\frac{ \hbar \omega_k}{2 \epsilon_0}} e^{i\mathbf{k}\cdot\mathbf{r}}   \mathbf{e}_\zeta(\mathbf{k}) \hat{a}_\zeta(\mathbf{k}) + \text{h.c.},
\label{basic-elec-expansion}
\end{equation}
where $\mathbf{k}$ denotes the wavevector, $\mathbf{e}_\zeta(\mathbf{k})$ are the polarizations of the photons with the wavevector $\mathbf{k}$ and $\hat{a}_\zeta(\mathbf{k})$ is their associated annihilation operator.  
We show in Appendix~\ref{apdx:e-field} that this expression can be recast as two separate expansions, one over the frequencies and one over the directions of propagation. 
A change of basis for the expansion over directions leads to the following expression for the field:
\begin{equation}\label{elec-expansion}
   \hat{\mathbf{E}}(\mathbf{r}) =    \sum_{\zeta=1,2} \sum_{i=1}^{\infty} \int \text{d}\omega\sqrt{\frac{\hbar\omega^3}{16 \pi^3 \epsilon_0 c^3}}\,  \bm{u}_{i,\zeta}(\mathbf{r},\omega) \hat{A}_{i,\zeta}(\omega) + \text{h.c.} 
\end{equation}
where $\bm{u}_{i,\zeta}(\mathbf{r},\omega)$ are spatial modes 
given by an integral  over the solid angle:
\begin{eqnarray} \label{mode-direction}
    \bm{u}_{i,\zeta}(\mathbf{r},\omega) 
    = \int\text{d}^2\Omega\, \mathbf{e}_\zeta(\theta,\phi)f_{i,\zeta}(\theta, \phi) 
    e^{i\frac{\omega}{c}\hat{\mathbf{k}}\cdot\mathbf{r}},
\end{eqnarray}
with $\mathbf{e}_\zeta(\theta,\phi)$ the polarizations of the 
plane wave propagating in direction  $\bf \hat{k}$ (unit vector) set by $(\theta,\phi)$, 
and $f_{i,\zeta}(\theta,\phi)$  
the weight of the wave propagating in this direction with polarization $\zeta$.
The annihilation operator $\hat A_{i,\zeta}(\omega)$ of the 
corresponding spatial mode at the given frequency $\omega$ reads:
\begin{equation}
    \hat{A}_{i,\zeta}(\omega) = \int \text{d}^2\Omega\, f_{i,\zeta}^*(\theta,\phi) \hat{a}_\zeta({\omega,\theta,\phi}) 
\end{equation}
where $\hat{a}_\zeta({\omega,\theta,\phi})$ is the annihilation operator of a photon in direction $\theta,\phi$ at frequency $\omega$ and with polarization $\zeta$. The bosonic operators verify the commutation relation $[ \hat{A}_{i,\zeta_1}(\omega), \hat{A}^\dagger_{j,\zeta_2}(\omega')] = \delta(\omega - \omega') \delta_{i,j} \delta_{\zeta_1,\zeta_2}$.
From now on we use $\bm{u}_{i,\zeta}(\mathbf{r},\omega) \approx \bm{u}_{i,\zeta}(\mathbf{r},\omega_0)=\bm{u}_{i,\zeta}(\mathbf{r})$ where $\omega_0$ is the resonant frequency of the atom, which assumes a quasi-monochromatic field (see more details in Appendix~\ref{apdx:e-field}) so that the amplitudes of the propagation modes do not change with frequency.

In practice, the choice of the $\bm{u}_{i,\zeta}$ basis is guided by intuition and depends on the problem. 
As an example, for the case of an atom spontaneously emitting, the emission pattern is dipolar, which suggests including the dipolar pattern in the basis, and then complete the basis with orthogonal modes. 
We show later that this is key to simplifying the description of the problem.

In the general case, for instance when an input field does not match the dipolar emission of the atom, the decomposition over multiple spatial modes must be kept. 
In this case, using Eq.~\eqref{elec-expansion} allows expressing the interaction of a two-level atom with the  free-space electric field as a discrete sum of continua, yielding, under 
the rotating wave approximation,
\begin{eqnarray} \label{general-int}
    \hat{H}_\text{int} = \hbar \sum_{\zeta=1,2} \sum_{i=1}^{\infty} \int \text{d} \omega \sqrt{\frac{\gamma_{i,\zeta}}{2\pi}}\left(\hat{\sigma}^- \hat{A}_{i,\zeta}^\dagger(\omega) + \text{h.c.} \right),
\end{eqnarray}
with the couplings $\gamma_{i,\zeta}$ given by:
\begin{eqnarray} \label{couplings-formula}
    \frac{\gamma_{i,\zeta}}{\Gamma_0} = \frac{3}{8\pi}|\mathbf{p}\cdot\bm{u}_{i,\zeta}(\mathbf{r}_0)|^2 \in[0,1],
\end{eqnarray}
where $\mathbf{r}_0$ is the atom's position, and $\Gamma_0 = \frac{d^2\omega_0^3}{3\pi \epsilon_0 \hbar c^3}$ its decay rate in free space. 
In waveguide QED, this ratio is often called $\beta$, and $\Lambda$ or $3\Lambda/(8\pi)$ for a free-space mode \cite{Chin2017,Wang2011,Goncalves2021}. 
This Hamiltonian provides the formal equivalence between a free-space atom and a multi-channel waveguide problem, as represented in Fig.~\ref{waveguide-problem}.

\subsection{Physical interpretation of the couplings} \label{sec:overlap}

Equation~\eqref{general-int} shows that the interaction between a mode $i$ and the atom is fully described by the couplings $\gamma_{i,\zeta}$, which satisfy the sum rule
$\sum_{\zeta=1,2}\sum_{i=1}^{\infty} \gamma_{i,\zeta}/\Gamma_0 = 1$
(see Appendix~\ref{apdx:total-coupling}).
To obtain an intuitive interpretation, we rewrite them as
\begin{equation}
\label{projection-pattern}
    \frac{\gamma_{i,\zeta}}{\Gamma_0} = \left|\int\text{d}^2\Omega\, \mathbf{E}_\text{dip}^*(\theta,\phi)\cdot\bm{f}_{i,\zeta}(\theta,\phi) \right|^2,
\end{equation}  
with $\bm{f}_{i,\zeta}(\theta,\phi)=\mathbf{e}_\zeta(\theta,\phi)f_{i,\zeta}(\theta, \phi) $
and $\mathbf{E}_\text{dip}(\theta,\phi)= \sqrt{\frac{3}{8\pi}}( \hat{\mathbf{k}}\times\mathbf{p}^*)\times \hat{\mathbf{k}}\,e^{-i\mathbf{k}\cdot\mathbf{r}_0}$  
the normalized mode radiated by an atom, with $\mathbf{\hat{k}} = \mathbf{k}/\lVert \mathbf{k} \rVert$ pointing in direction $(\theta,\phi)$. 
The  coupling of an atom to a mode is thus the projection of the mode pattern onto the atomic emission pattern.
For example,  the coupling of a laser beam to the atom  is obtained by projecting the spatial mode of the laser, $\bm{f}_{{\rm L}}(\theta,\phi)$
onto the dipolar pattern  \cite{sondermann2,Sondermann2015} (see Sec.~\ref{coupling-computations}). 
Since the dipole emission is nearly constant over a small numerical aperture, Eq.~\eqref{projection-pattern} shows
that the coupling is proportional to the solid angle covered by the
beam, i.e. $\gamma_{i,\zeta}/\Gamma_0 \propto \Delta\Omega_{i,\zeta}/4\pi$.

\subsection{SLH triple of a free-space atom} \label{sec:triplet}

The interaction Hamiltonian~\eqref{general-int} is of the form of Eq.~\eqref{general-L}, hence directly giving the SLH triple of a single atom in free space by identification. 
The $\hat{\mathbf{L}}$ component  contains a list of operators that are identified as $\hat{L}_{i,\zeta}=\sqrt{\gamma_{i,\zeta}}\,\hat{\sigma}^-$, similarly to the 1D case.
Furthermore, we have explicit knowledge of the structure of all the decay channels, as we constructed them through our choice of basis: each operator $\hat{L}_{i,\zeta}$ couples to a directional continuum $\hat{A}_{i,\zeta}^\dagger(\omega)$ describing photons propagating in spatial mode $\bm{u}_{i,\zeta}(\mathbf{r})$. 
Also, $S=I $, and the internal Hamiltonian of the atom is unchanged.
Thus, the SLH triple of an atom in free space is:
\begin{eqnarray} \label{slh-atom}
    (S,\hat{\mathbf{L}},\hat{H}) = \left(I,
\begin{bmatrix}
\sqrt{\gamma_{1,1}}\hat{\sigma}^- \\
\sqrt{\gamma_{2,1}}\hat{\sigma}^- \\
\vdots
\end{bmatrix},
\hbar \omega_0 \hat{\sigma}^+ \hat{\sigma}^- \right)
\end{eqnarray}
Finally, applying the  input-output approach \cite{steck,Gardiner1985} to one of those channels (spatial mode), we find
\begin{eqnarray} \label{radiated-field}
    \hat{A}_{i,\zeta}^\text{out}(t) &=&-i \sqrt{\gamma_{i,\zeta}}\hat{\sigma}^-(t) \nonumber\\&=& -i\sqrt{\frac{3\Gamma_0}{8\pi}} \left(\mathbf{p}\cdot\bm{u}_{i,\zeta}(\mathbf{r}_0)\right)^*\hat{\sigma}^-(t),
\end{eqnarray}
which gives the field radiated by an atom in an arbitrary mode $\bm{u}_{i,\zeta}(\mathbf{r})$, with no input field in that mode. 

\subsection{Reduction to a 1D case: the dipolar mode}

As mentioned above, the choice of basis depends on the problem of interest. 
In particular, if no mode is imposed externally, 
choosing a basis which contains the dipole emission mode leads naturally to a lossless 1D case.  
Indeed, let us take for $\bm{u}_{1,1}({\bf r})$  the emission mode of the  two-level atom, so that  the normalized pattern in Eq.~\eqref{mode-direction} is
\begin{equation} \label{dipole-pattern}
f_\text{dip}(\theta, \phi) = \sqrt{\frac{3}{8\pi}}\sqrt{1 - |\mathbf{p}\cdot \hat{\mathbf{k}}|^2  } \,e^{-i\frac{\omega_0}{c}\hat{\mathbf{k}}\cdot\mathbf{r}_0} ,
\end{equation}
and $\mathbf{e}_\text{dip}(\theta,\phi) = \left( \hat{\mathbf{k}}\times\mathbf{p}^*\right)\times \hat{\mathbf{k}}\,/\sqrt{1 - |\mathbf{p}\cdot \hat{\mathbf{k}}|^2  }$. 
From Eq.~\eqref{projection-pattern}, the coupling to the mode $\bm{u}_{1,1}$ 
is $\gamma_{1,1}=\Gamma_0$ and  $\gamma_{i,\zeta}=0$ for all other modes (sum rule).
With this choice of basis, the interaction Hamiltonian reduces to
\begin{equation} \label{dipole-1D}
    \hat{H}_\text{int} = \hbar  \int \text{d} \omega \sqrt{\frac{\Gamma_0}{2\pi}}\left(\hat{\sigma}^- \hat{A}_\text{dip}^\dagger(\omega) + \hat{\sigma}^+ \hat{A}_\text{dip}(\omega)\right)
\end{equation}
where $\hat{A}_\text{dip}(\omega)= \sqrt{\frac{3}{8\pi}}\int\text{d}^2\Omega\, \sqrt{1 - |\mathbf{p}\cdot\hat{\mathbf{k}}|^2} \, \hat{a}_\text{dip}(\omega,\theta,\phi)\allowbreak e^{+i\frac{\omega_0}{c}\hat{\mathbf{k}}\cdot\mathbf{r}_0}$, and $\hat{a}_\text{dip}^\dagger(\omega,\theta,\phi)$ creates a photon in direction $\theta,\phi$, with frequency $\omega$ and polarization $\mathbf{e}_\text{dip}(\theta,\phi)$.
The problem is now equivalent to the one of an atom perfectly coupled to a 1D directional waveguide.

\section{Examples of couplings to an external field} \label{sec:coupling}

We emphasized in the previous section that the interaction between an atom and a mode is governed by the couplings $\gamma_{i,\zeta}$ and we showed that choosing the dipolar mode makes the problem one-dimensional. 
However, in general, the spatial mode populated or collected is not the emission mode of the atom.
Here we consider the practical problem of the coupling of an atom to a laser beam, calculate its largest value, and interpret, within the SLH framework, two methods to enhance the coupling demonstrated experimentally.

\subsection{Coupling to a laser beam} \label{coupling-computations}

\begin{figure}
    \centering
    \includegraphics[width=\columnwidth]{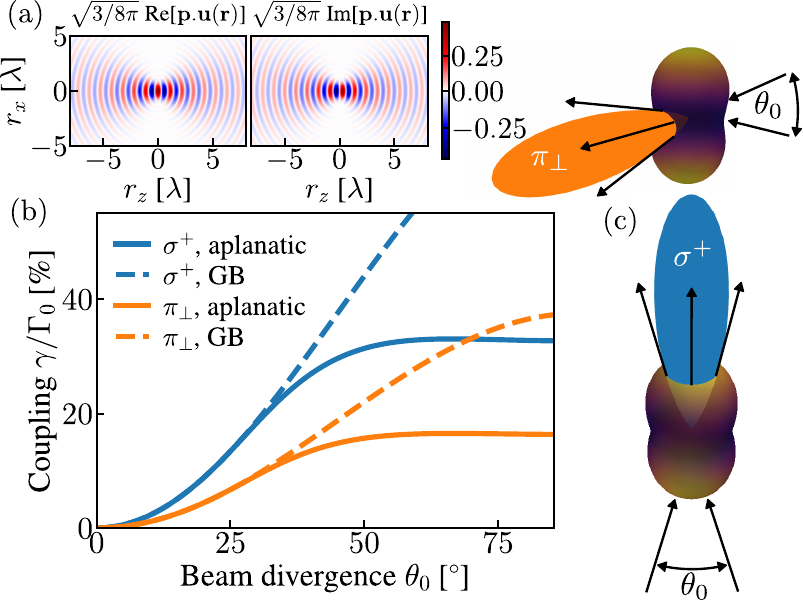}
    \caption{(a) Real and imaginary part of the spatial mode of the laser resulting from Eqs.~\eqref{mode-laser} and \eqref{mode-direction} with $\theta_0=\pi/5$. 
    (b) Couplings $\gamma/\Gamma_0$ of an atom to a laser beam as a function of the divergence angle for two models: the Gaussian paraxial approximation (GB) and the aplanatic optical system (see text). 
    (c) Schematic representation of the overlap of the laser beam pattern with a circular dipole pattern.}
    \label{couplings}
\end{figure}

The simplest description of a laser beam relies on a Gaussian (paraxial) approximation of its spatial profile, which is not an exact solution of Maxwell's equations. 
We therefore cannot directly use Eq.~\eqref{mode-direction} to calculate the coupling. 
Instead we use the expression given in Ref.~\cite{Kurtsiefer-theory} for the coupling of an atom to a Gaussian laser beam \footnote{With the notation of Ref.~\cite{Kurtsiefer-theory}, $\gamma_{\rm G}/\Gamma_0=R_{\rm sc}/4$.}, $\gamma_{\rm G}/\Gamma_0=\frac{3}{4}|\mathbf{p}\cdot\mathbf{e}|^2 \sin^2\theta_0$ with the diffraction limit set by the waist of the beam $w_0$, $\sin\theta_0=\frac{\lambda}{\pi w_0}$. 
We plot in Fig.~\ref{couplings} $\gamma_{\rm G}/\Gamma_0$ as a function of $\theta_0$ for two polarizations of the laser. 
We observe that the coupling increases beyond 50\% at large $\theta_0$, which is unphysical as a single beam can cover only half of the directions. 

To go beyond the paraxial approximation, we use instead the pattern function 
\begin{align} \label{mode-laser}
    f(\theta,\phi) &= \frac{1}{\mathcal{N}} \sqrt{\cos\theta}\,
      \exp\!\left( -\frac{\sin^2\theta}{\sin^2\theta_0} \right) && \text{for } \theta < \pi/2, \nonumber\\
    f(\theta,\phi) &= 0 && \text{for } \theta \geq \pi/2,
\end{align}
where $\mathcal{N}=\sqrt{\pi/2}\,\sin\theta_0$ is a normalization constant.
This form is chosen to match a Gaussian profile focused by an aplanatic
(aberration-corrected) optical system which follows the Abbe sine
condition (see Appendix~\ref{polar-beam}). 
For the polarization $\mathbf{e}(\theta,\phi)$, we construct a vector polarized circularly or linearly, and orthogonal to $\mathbf{k}$, such that the mode is a solution of Maxwell's equations (see Appendix~\ref{polar-beam}).

Figure~\ref{couplings} shows the  numerical results of the atom-beam
coupling as a function of $\theta_0$, for two different
incident directions. 
The results  agree with the Gaussian model at small $\theta_0$, as they should. At higher numerical aperture, the couplings saturate at values much lower than 50\%. 

\subsection{Waveguide picture of the finite coupling } \label{equivalence}

\begin{figure}
    \centering
    \includegraphics[width=1\columnwidth]{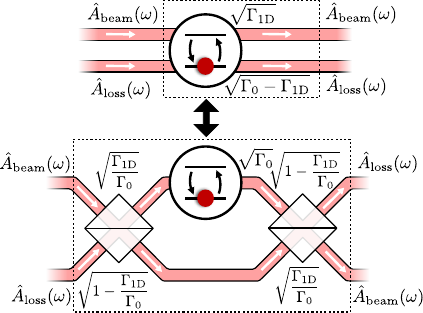}
    \caption{Equivalence between an imperfectly coupled atom 
    and an atom in a Mach-Zehnder interferometer.}
    \label{beamsplitter-equivalence}
\end{figure}

To interpret the finite value of the coupling between a laser and the atom, we use the SLH formalism to obtain the equivalence presented in Fig.~\ref{beamsplitter-equivalence}, and formally derived in Appendix~\ref{apdx:mach-zender}. 
It shows that an  atom imperfectly coupled to a laser mode $\hat A_{\rm beam}(\omega)$ can be understood as an atom placed in a Mach-Zehnder interferometer mixing $\hat A_{\rm beam}(\omega)$ with a loss channel $\hat A_{\rm loss}(\omega)$ that combines all the spatial modes besides the laser's. 
The atom is now perfectly coupled to a fraction $\Gamma_\text{1D}/\Gamma_0$ of the light in one arm that then interferes with the light in the second arm. 

This interpretation is consistent with a classical picture. 
The fraction of light interacting with the atom, for which $\Gamma_\text{1D}=\gamma_{\rm G}$, is $\gamma_{\rm G}/\Gamma_0=\frac{3}{4}(\lambda/\pi w_0)^2=\sigma_0/(2A_\text{laser})$, with $\sigma_0=3\lambda^2/(2\pi)$ the resonant scattering cross section of the atom and $A_\text{laser} = \pi w_0^2$ the cross section of the laser beam:  the light outside of the scattering cross section $\sigma_0$ does not interact with the atom, as expected. 

Beyond providing an intuitive picture and explaining to what extent one can consider an atom interacting with an electromagnetic mode as a 1D model, this equivalence can serve as a convenient tool for calculations. 
For example, it becomes easy to derive the transmission of an atom driven by classical light. In particular, in the weak drive regime, the atom acts as a $\pi$ phase shifter, and hence the transmission is minimal for $\Gamma_\text{1D}/\Gamma_0=0.5$ as shown in Ref.~\cite{Goncalves2021}. 
It also explains why a low coupling typically destroys the negativity of the radiated light \cite{Leonhardt2025} as it induces beamsplitter losses.

\subsection{Doubling the coupling to a beam} \label{double-coupling}

As seen in the previous section, the coupling of an atom to a single laser beam is limited to $\sim 0.3 \Gamma_0$, making it hard to use it as an efficient atom-light interface. 
It has however been proposed and demonstrated experimentally \cite{Chin2017} that sending the laser light in two counter-propagating directions leads to a doubling of the coupling parameter, the so-called 4$\pi$ microscopy \cite{Hell1992}. 
Here we use the SLH formalism to derive this property. 

\begin{figure}
    \centering
    \includegraphics[width=\columnwidth]{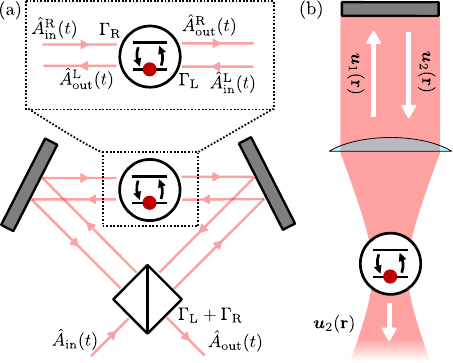}
    \caption{(a) Optical assembly used for doubling the coupling between an atom and a single propagating beam, by splitting the latter into two incident beams interacting with the atom. 
    (b) Schematic representation of the coupling of an atom to a single spatial electromagnetic mode reflected by a mirror.}
    \label{combine-2-modes}
\end{figure}

The setup is represented in Fig.~\ref{combine-2-modes}(a). 
An incident laser beam $\hat A_\textrm{in}$ is split by a beamsplitter and illuminates the atom from two opposite directions. The respective atom-laser couplings are
$\Gamma_\textrm{L}$ and $\Gamma_\textrm{R}$. 
Using the SLH feedback reduction rule (see Appendix \ref{apdx:doubling-coupling}), the two initial jump operators  $\hat{L}_\textrm{R} = \sqrt{\Gamma_\textrm{R}}\,\hat{\sigma}^-$ and $\hat{L}_\textrm{L} = \sqrt{\Gamma_\textrm{L}}\,\hat{\sigma}^-$ merge into a single one $\hat{L} = \sqrt{\Gamma_\textrm{R} + \Gamma_\textrm{L}} \, \hat{\sigma}^-$, now emitting light in the mode $\hat A_\textrm{out}$ going out of the beamsplitter. 
When the situation is symmetric ($\Gamma_\textrm{L}=\Gamma_\textrm{R}$), the coupling is doubled. 
The jump operators associated with the modes other than $\rm{L,R}$ are unaffected.
This argument is valid when the atom is located at an antinode of the standing wave formed by the two counter-propagating beams: 
the position of the atom must be controlled to better than the wavelength of the light \cite{Copie2026}. 

 \subsection{Application to an atom in front of a mirror}

As a last application of the SLH formalism, we revisit the experiment where a single atom is placed  at the focal point of a high-numerical-aperture objective followed by  a mirror reflecting back part of the fluorescence light onto the atom \cite{Eschner2001}.

The setup is shown in Fig.~\ref{combine-2-modes}(b). 
Here, a convenient mode basis contains the mode going towards the mirror $\bm{u}_1(\mathbf{r})$ (coupling to the atom $\gamma_1$ given by Eq.~\eqref{couplings-formula}), as well as the reflected one  $\bm{u}_2(\mathbf{r})$ (coupling $\gamma_2$).
Formally, the mirror re-routes the output of mode $\bm{u}_1(\mathbf{r})$ into the input of mode $\bm{u}_2(\mathbf{r})$ (see Fig.~\ref{combine-2-modes}(b)). 
Using again the SLH feedback reduction rule, valid in the Born-Markov approximation and a negligible retardation due to the propagation, leads to the new triple for the (atom+mirror) system: 
$S=I$, $\hat L_1=0$, $\hat L_2=\left( \sqrt{\gamma_2} + e^{i2k_0L}\sqrt{\gamma_1} \right) \hat{\sigma}^- $, and $\hat H=\hbar\sqrt{\gamma_2 \gamma_1} \sin(2k_0L)\, \hat{\sigma}^+ \hat{\sigma}^-$ where $L$ is the distance between the atom and the mirror.

For a perfectly reflecting mirror,  $\gamma_1 = \gamma_2=\gamma$ and the coupling of the atom to mode 2 is now $\gamma_{2,\text{m}} = \gamma\left| 1 + e^{i2k_0L} \right|^2$. 
This coupling, resulting from an interference, can reach $4\gamma$. 
The total decay rate of the atom is, using the sum rule,
$\Gamma_\textrm{m}= \gamma_{2,\text{m}}+\sum_{i=3}^{\infty} \gamma_i = \Gamma_0 \left(1+ 2\frac{\gamma}{\Gamma_0} \cos(2k_0 L) \right)$, contrary to the previous example in Sec.~\ref{double-coupling}. 
The new Hamiltonian $\hat H$ encodes an energy shift induced by the mirror \cite{Eschner2001,Wilson2003}. 

\section{Application of the virtual cavity formalism to arbitrary spatial modes} \label{dynamics-equation}

In this section,
we apply the virtual cavity method to the interaction of an atom in free space
with a discrete set of continua corresponding to different spatial modes. 
We then apply the approach to three illustrative situations.

\subsection{Governing equations and principle of the numerical simulations}

\begin{figure}
    \centering
    \includegraphics[width=1\columnwidth]{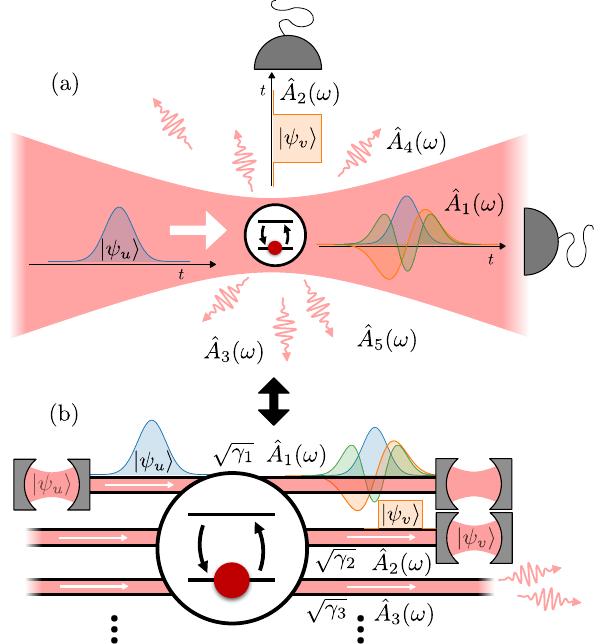}
    \caption{(a) Interaction of an atom with an incident light pulse in a state $|\psi_u\rangle$. The light is collected either in the direction of the pulse (mode $\hat A_1(\omega)$) or sideways (mode $\hat A_2(\omega)$). 
    (b) Equivalent situation with the atom coupled to  a set of 1D waveguides representing the electromagnetic spatial modes $\hat A_i(\omega)$ (coupling $\gamma_i$), described by Eq.~\eqref{general-int}. 
    The virtual cavities are placed only on the waveguides representing the modes of interest ($N_s=2$), here the excitation one and an orthogonal one.}
    \label{beam-waveguides}
\end{figure}

To apply the virtual cavity approach, we use the SLH triple derived in 
Sec.~\ref{sec:triplet} and the interaction Hamiltonian~\eqref{general-int}. 
We initially populate only 
the incoming spatio-temporal modes of interest with virtual cavities.
The outgoing field can be computed in any spatio-temporal mode, again by coupling virtual cavities to each of them, as  represented in Fig.~\ref{beam-waveguides}. 

Using the SLH formalism \cite{Combes2017}, we eliminate the continua $\hat A_{i,\zeta}(\omega)$ and obtain a Hamiltonian of the same form 
as Eq.~\eqref{molmer-H}, but now generalized to an arbitrary number $N_s$ of spatial modes, chosen depending on the problem considered: 
\begin{eqnarray} \label{hamiltonian-cavities}
    \hat{H}(t) =  \frac{i\hbar}{2} \sum_{k=1}^{N_s} \left(   \sqrt{\gamma_k}g_{u_k}(t)\hat{a}_{u_k}^\dagger \hat{\sigma}^- \right.& 
 \nonumber  \\ 
 + \sqrt{\gamma_k}  g_{v_k}^*(t) \hat{\sigma}^+ \hat{a}_{v_k} 
+ g_{u_k}(t) g_{v_k}^*(t) &   \hat{a}_{u_k}^\dagger \hat{a}_{v_k} 
- \text{h.c.}  \Bigr)
\end{eqnarray}
Here the $g_{u_k,v_k}(t)$ are related to the input and output temporal profiles of the mode $k$, $u_k(t)$ and $v_k(t)$. 
Likewise, the jump operators are
\begin{eqnarray}
\hat{L}_k(t) &=& \sqrt{\gamma_k} \, \hat{\sigma}^- + g_{u_k}^*(t) \hat{a}_{u_k} + g_{v_k}^*(t) \hat{a}_{v_k}, \,\, k\in [\![1,N_s]\!] \nonumber\\ 
\hat{L}_\text{loss} &=&  \sqrt{\Gamma_{\rm loss}} \, \hat{\sigma}^-, 
\end{eqnarray}
with $\Gamma_{\rm loss}=\Gamma_0 - \sum_{k=1}^{N_s}\gamma_k$. 
The loss operator represents the light emitted in spatial modes other than those of interest and combined into a single electromagnetic mode (see more details in Appendix~\ref{apdx:mach-zender}), as introduced phenomenologically in Ref.~\cite{Leonhardt2025}.
These operators govern the dynamics through the master equation:
\begin{eqnarray} \label{master-N-modes}
    \frac{d\hat{\rho}}{dt} = -{i\over \hbar}\left[\hat{H}(t),\hat{\rho} \right] +  \mathcal{L}_\text{loss}[\hat{\rho}]+ \sum_{k=1}^{N_s}\mathcal{L}_k [\hat{\rho}] 
\end{eqnarray}
where $\hat{\rho}$ is the density operator of the (atom+cavities) system, acting in the Hilbert space $\mathcal{H}_\text{atom} \otimes_{k=1}^{N_s}\mathcal{H}_{u_k}\otimes \mathcal{H}_{v_k}$, and $\mathcal{L}_i[\rho]=\hat L_i\hat \rho \hat L_i^\dagger-1/2\{\hat L_i^\dagger\hat L_i,\hat \rho\}$. 
We now have the necessary ingredients to perform numerical simulations of pulses of light, in an arbitrary  spatio-temporal  mode and quantum state. 
In practice, we keep the number of virtual cavities to a minimum, to minimize the computational cost. 

In the examples below, we simulate the master equation~\eqref{master-N-modes} for the  light resonant with the atom, using the Python library QuTiP \cite{qutip}.
Times are given in units of $\Gamma_0^{-1}$.  
We use two cavities so that the dimension of the Hilbert space is $N\times 2\times M$, where $N$ and $M$ are the truncations of the input and output cavities, and we check that the value of the truncations does not modify the results.
As for the coupling between atom and light, we take the values found in Sec.~\ref{coupling-computations}.

\subsection{Rabi oscillations driven by a coherent state} \label{rabi-oscillations}

First, to build an intuition, we consider a single atom, initially in its ground state, driven by a coherent pulse of light $\ket{\psi_\text{in}}=\ket{\alpha}$, hence with an average number of photons $\langle\hat{N}\rangle_\text{in}=|\alpha|^2$. 
We use an atom-laser coupling $\gamma_1=0.2\,\Gamma_0$ (see Sec.~\ref{coupling-computations}). 

We couple the input and output cavities to the same spatio-temporal mode,
thus $N_s=1$, and take the same rectangular temporal profile of duration $\Delta t$ for the input and output modes so that $u(t)=v(t)$. 
This detection scheme could be realized experimentally with homodyne detection, where the light transmitted through the atom in the direction of the laser interferes with a reference coherent state in the same spatio-temporal mode. 
Here $|\alpha|^2=225$, and we truncate the Hilbert spaces such that the coherent state is normalized up to $1 \times 10^{-3}$, requiring an input Hilbert space of dimension $N=275$.

\begin{figure}
    \centering
    \includegraphics[width=\columnwidth]{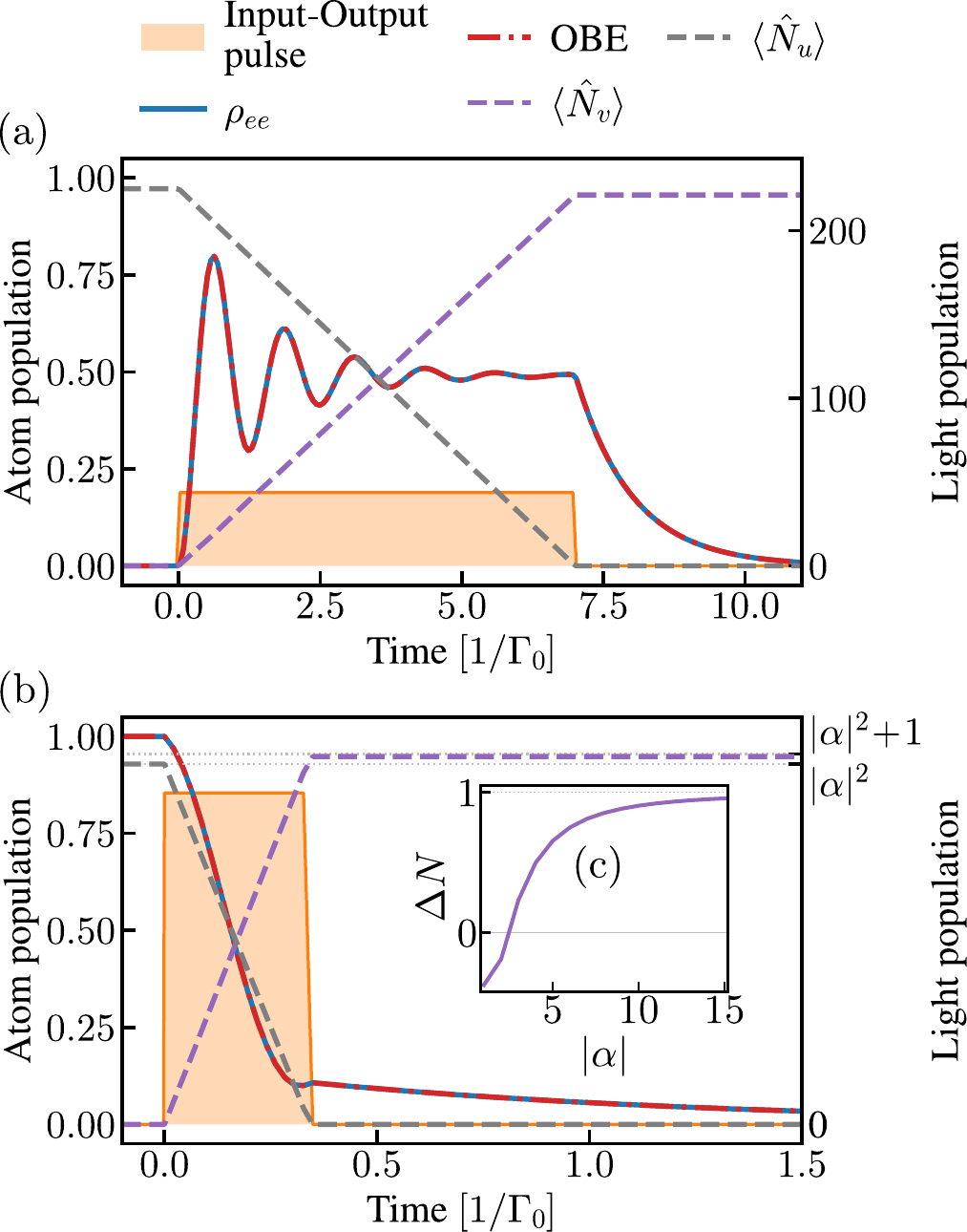}
    \caption{Two-level atom interacting with a square pulse of light in a coherent state, with a spatial coupling
    $\gamma_1=0.2\,\Gamma_0$.
    Dashed line: OBE with the Rabi frequency of Eq.~\eqref{correct-rabi}. 
    (a) Atom initially in its ground state driven by a coherent state with $|\alpha|^2=225$ photons, and duration $\Delta t=7/\Gamma_0$. 
    (b) Atom initially excited, driven by a coherent state with $|\alpha|^2=36$ and $\Delta t=0.34/\Gamma_0$.
    (c) Net gain of photons in the incident light pulse $\Delta N = \langle\hat{N}_v(\infty)\rangle - \langle\hat{N}_u(0)\rangle$ as a function of $|\alpha|$.}
    \label{rabis}
\end{figure}

We plot in Fig.~\ref{rabis} the excited state population $\rho_{ee}(t)=\langle\hat\sigma^+\hat\sigma^-\rangle$, which exhibits the expected Rabi oscillations. 
We also plot the number of photons $ \langle\hat N_u\rangle = \langle \hat a_u^\dagger\hat a_u\rangle$ in the input cavity, corresponding to the temporal mode $u(t)$, and $\langle \hat N_v\rangle =\langle\hat a_v^\dagger\hat a_v\rangle$ in the output cavity, corresponding to $v(t)$. 
The number of photons in the output cavity grows during the pulse, yet does not reach $|\alpha|^2=225$, but only $\approx 221.4$, as expected, since (i) part of the light is scattered outside the spatial mode of the laser, and (ii) the transmitted light does not have exactly the same temporal profile as the detection mode $v(t)=u(t)$, hence some photons are in other temporal modes.

We compare the evolution of the population with the one obtained from the Optical Bloch Equations (OBE), using for the Rabi frequency the expression derived in Appendix~\ref{apdx:correct-rabi},
\begin{equation} \label{correct-rabi}
    \Omega = 2\sqrt{\gamma_1\langle\hat{N}\rangle/\Delta t},
\end{equation}
with $\langle\hat{N}\rangle=|\alpha|^2=225$ and $\Delta t = 7/\Gamma_0$ the duration of the square pulse. 
In practice $\langle\hat{N}\rangle/\Delta t=P_0/(\hbar\omega)$ with $P_0$ the laser power. 
This formula connects the coupling of a spatial mode to experimentally accessible quantities. The two curves overlap perfectly: a coherent pulse in a truncated Hilbert space does reproduce the classical drive of the OBE.

\subsection{Stimulated emission}

The previous example showed that when driving an atom with $\gamma_1=0.2\Gamma_0$, some photons are scattered in spatio-temporal modes other than the one  of the laser. 
Here, we explain how to force the emission of a photon in a given spatio-temporal mode, despite a low coupling, and recover stimulated emission.

We start with an excited atom, and drive it down to the ground state with a square laser pulse. We use the same equations and the same coupling as in Section~\ref{rabi-oscillations}.
The input pulse is here in a coherent state with $|\alpha|^2=36$, and its duration is chosen using Eq.~\eqref{correct-rabi} to obtain a $\pi$-pulse, $\Delta t=\pi^2/(4\gamma_1|\alpha|^2)$.

Since the output cavity is coupled to the spatio-temporal mode used to stimulate the emission, we can compute any quantity in this mode. 
Figure~\ref{rabis}(b,c) shows that at the end of the interaction, the output cavity contains $\langle\hat{N}_v\rangle = 36.8$ photons, almost one more than the input pulse. 
Figure~\ref{rabis}(c) indicates that with a sufficiently large number of photons in the input pulse,
the atom is deterministically driven down and one photon is added on average to the stimulating pulse, i.e. to the same spatio-temporal mode, despite the imperfect coupling $\gamma_1=0.2\Gamma_0$. 
The residual emission of photons into other spatial modes is due to spontaneous emission.
However, stimulated emission does not lead to the generation of quantum light: the resulting state of light is almost identical  to the input one.

\subsection{Quantum state of the light emitted sideways}

In the previous example, we considered only the spatial mode of the excitation laser, and the light scattered in all other directions was  treated as losses: the situation was thus effectively one-dimensional. 
Our generalization of the virtual cavity technique to the 3D, free-space case allows us to calculate the state of
the light emitted in directions other than the laser's.
This requires the use of two different, orthogonal spatial modes: one for the drive (temporal mode $u_1(t)$), and one for the light collected sideways (temporal mode $v_2(t)$)
(for a generalization to non-orthogonal modes, see App.~\ref{apdx:any-spatial-modes}).

This situation, represented in Fig.~\ref{beam-waveguides}, is
described by a master equation with the Hamiltonian
\begin{equation} \label{h-sideways}
    \hat{H}(t) = \frac{i\hbar}{2}\left( \sqrt{\gamma_1}\, g_{u_1}(t)\, \hat{a}_{u_1}^\dagger \hat{\sigma}^-
    + \sqrt{\gamma_2}\, g_{v_2}^*(t)\, \hat{\sigma}^+ \hat{a}_{v_2}
    - \text{h.c.}\right),
\end{equation}
and the jump operators
\begin{align} \label{L-sideways}
\hat{L}_1(t) &= \sqrt{\gamma_1}\, \hat{\sigma}^- + g_{u_1}^*(t)\, \hat{a}_{u_1}, \nonumber\\
\hat{L}_2(t) &= \sqrt{\gamma_2}\, \hat{\sigma}^- + g_{v_2}^*(t)\, \hat{a}_{v_2}, \\
\hat{L}_\text{loss} &= \sqrt{\Gamma_0-\gamma_1-\gamma_2}\, \hat{\sigma}^-, \nonumber
\end{align}
where $\gamma_1$ is the coupling to the spatial mode of the drive, $\gamma_2$ the coupling to the collected spatial mode (orthogonal to the drive), and $\Gamma_0-\gamma_1-\gamma_2$ corresponds to the light outside both spatial modes \footnote{ 
As mode 2 is initially empty and as we are not interested in the drive
mode after the interaction, we do not include the corresponding cavities in Eq.~\eqref{h-sideways}.}.

To reduce the numerical cost, we use a  driving field in a coherent state, and describe the field of the input cavity by a complex number.
The Hamiltonian thus reads
\begin{equation}
    \hat{H}(t) = \frac{i\hbar}{2}\left( \Omega(t)\, \hat{\sigma}^-
    + \sqrt{\gamma_2}\, g_{v_2}^*(t)\, \hat{\sigma}^+ \hat{a}_{v_2}
    - \text{h.c.}\right),
\end{equation}
with $\Omega(t)$ the Rabi frequency given by Eq.~\eqref{correct-rabi}. 
The jump operators become $\hat{L}_1=\sqrt{\gamma_1}\,\hat{\sigma}^-$, $\hat{L}_2(t)$ and $\hat{L}_\text{loss}$ are unchanged.
As $\hat{L}_1$ now has the same form as the losses,  the two can be merged into a jump operator $\sqrt{\Gamma_0-\gamma_2}\,\hat{\sigma}^-$.
The master equation then evolves the state $\hat \rho$ of the atom and the output cavity, and we truncate the Hilbert space of the cavity to $M=25$. 
The state of the spatio-temporal mode selected by the output cavity is
obtained by tracing out the atom,
$\hat{\rho}_\text{light}=\text{Tr}_\text{atom}(\hat{\rho})$, and we
compute its Wigner distribution at the end of the interaction.

\begin{figure}
\centering
  \includegraphics[width=1\columnwidth]{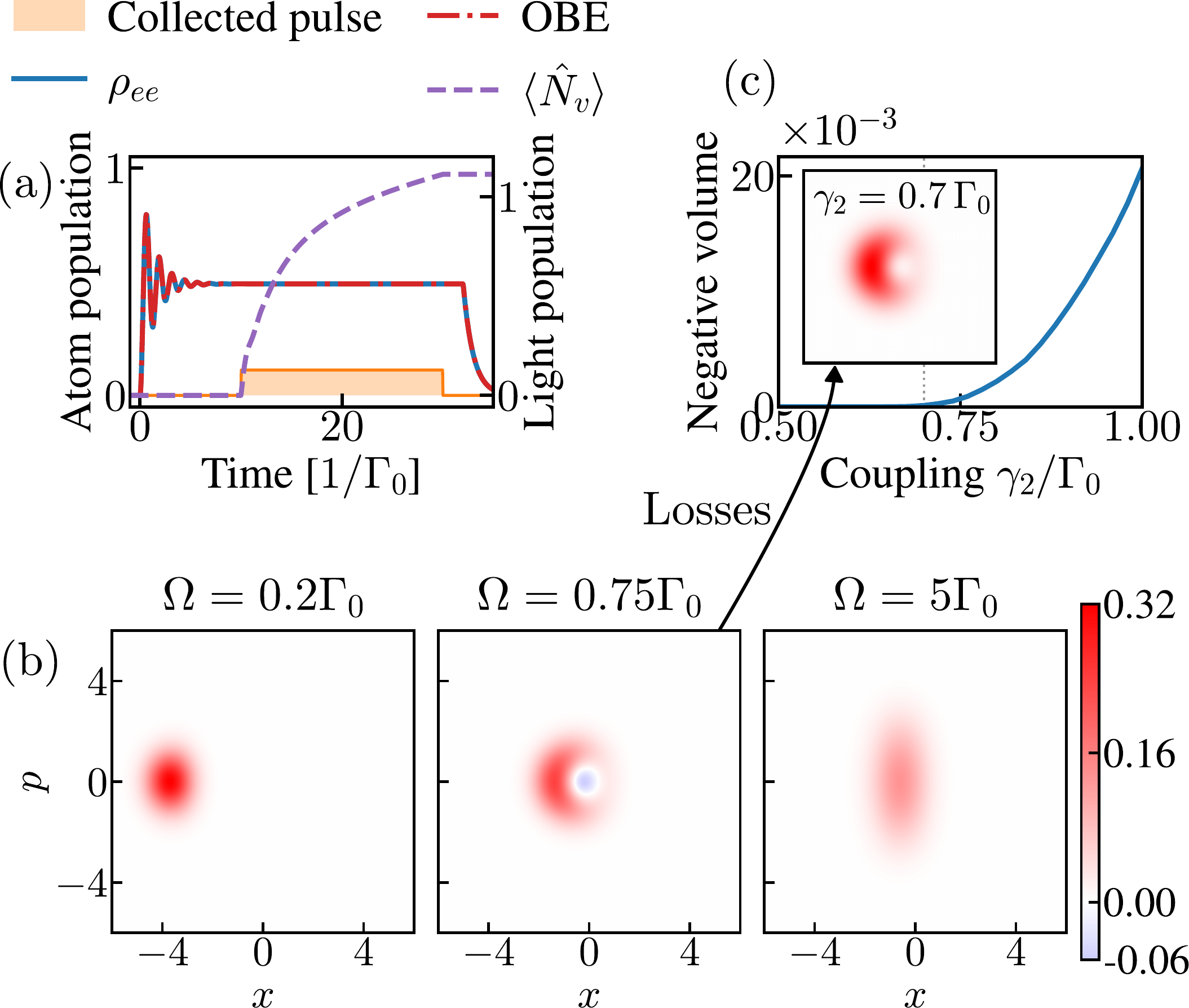}
  \caption{(a) Excited state population of an atom driven by a classical field with Rabi frequency $\Omega=5\Gamma_0$.  
  (b) Wigner distributions $W(x,p)$ of the light field radiated sideways in mode 2 (see text and Fig.~\ref{beam-waveguides}) for three Rabi frequencies $\Omega=(0.2,0.75,5) \Gamma_0$.  
  The radiated field is projected onto square temporal modes of various durations $\Delta t=(200,4.3,20)/\Gamma_0$, in the steady state, assuming a perfect spatial collection of the radiated light in (a) and (b), or a partial one in (c) (see text).
  (c) Integral of the negative part of $W(x,p)$ (negative volume) as a function of the collection coupling $\gamma_2/\Gamma_0$.
  }
\label{sideways-drive}
\end{figure}

We first consider the case where all the light not in the spatial mode of the laser is collected in mode 2, i.e. $\gamma_2=\Gamma_0-\gamma_1$. 
We further assume that the drive is weakly focused so that  $\gamma_1\ll\Gamma_0$ and thus $\gamma_2\simeq\Gamma_0$. 
The collection mode $v_2(t)$ is a square pulse of variable duration $\Delta t$, starting once the atom has reached its steady state (orange box in Fig.~\ref{sideways-drive}a), similarly to the filter used in Ref.~\cite{Quijandria2018} for an atom in 1D.
Figure~\ref{sideways-drive}(b) shows the results for three Rabi frequencies. 
When the atom is driven well below saturation, it radiates a coherent field, phase-shifted by $\pi$ with respect to the laser field, as expected for a classical dipole. 
In the strong driving case, on the contrary, the Wigner distribution is anisotropic, suggesting squeezing of the light \cite{squeezed-steady-state}.
In the intermediate regime $\Omega=0.75\,\Gamma_0$ (Fig.~\ref{sideways-drive}b) and for collection times of a few $\Gamma_0^{-1}$, the collected state resembles a single-photon state, with a negative Wigner distribution $W(x,p)$. 
As $\Delta t$ increases, this state tends to a coherent state. 
This is consistent with the results of Refs.~\cite{Quijandria2018,Strandberg2019}, obtained for an atom in front of a mirror in 1D, where the largest negativity is found for collection times of about $4/\Gamma_0$ and a drive close to saturation.

Finally, we analyze the more realistic setting where only part of the radiated light is collected, i.e. $\gamma_2<\Gamma_0$, keeping $\gamma_1+\gamma_2 = \Gamma_0$.
Figure~\ref{sideways-drive}(c) shows that the negativity of the Wigner distribution is lost as soon as $\gamma_2<0.7\,\Gamma_0$. 
This is expected, since an imperfect collection efficiency is equivalent to beamsplitter losses. 
To increase the efficiency, one could, for instance, collect light from two opposite directions (Section~\ref{double-coupling}).

\section{Conclusion and Outlook} \label{sec:conclusion}

To summarize, we have derived a complete framework to  describe the interaction between an atom in free space and a pulse of resonant light in an arbitrary quantum state and spatio-temporal mode.  
To do so we have used an expansion of the free-space electric field in terms of a discrete set of continua. 
As a consequence the interaction between atom and field reduces to the interaction between the atom and a discrete set of 1D waveguides representing spatial modes and  characterized by a single coupling constant for each mode.
To develop an intuition, we gave several examples of couplings in practical situations.
We obtained the SLH triple of the free-space atom. 
This allowed us to generalize the virtual cavity approach initially introduced in Ref.~\cite{Kiilerich2020} for the 1D case to the 3D, free-space case. 
This framework makes it possible to calculate the quantum state of the light scattered by an atom in a mode different from the one of the driving laser. 

In a companion paper \cite{N-atom-paper} we generalize our formalism to the case of  an ensemble of interacting two-level atoms, thus providing an efficient framework for the description of atom-light interfaces featuring collective behaviors. 

\begin{acknowledgments}
We thank V. R. Christiansen and K. Mølmer, as well as
the members of the PANDA collaboration for discussions. 
This project has received funding by the Agence Nationale de la Recherche (ANR-22-PETQ-0004 France 2030, project QuBitAF), by the European Union (ERC AdG ATARAXIA 101018511), from the EU’s Horizon Europe program under grant agreement No. 101115420  (PANDA project) and the Horizon Europe program HORIZON-CL4- 2022-QUANTUM-02-SGA (project 101113690 PASQuanS2.1).  
G.~T.~acknowledges funding by the Paris Saclay Quantum Center.\\
\end{acknowledgments}

\appendix

\section{Free-space electric field expansion} \label{apdx:e-field}

We start with the expression of the quantized field expressed in the plane wave basis \cite{steck,cohen}:
\begin{eqnarray} \label{basic-elec-expansion-apdx}
\hat{\mathbf{E}}(\mathbf{r}) =  
\sum_{\zeta=1,2} \int {\text{d}^3\mathbf{k} \over (2\pi)^{3/2}}
\sqrt{\frac{ \hbar \omega_k}{2 \epsilon_0}} e^{i\mathbf{k}\cdot\mathbf{r}}
\mathbf{e}_\zeta(\mathbf{k}) \hat{a}_\zeta(\mathbf{k}) + \text{h.c.} 
\end{eqnarray}
with $\omega_{k}=c k$ and where $\zeta$ labels one of the two polarizations described by the vectors $\mathbf{e}_{\zeta}({\bf k})\perp\mathbf{k}$. The continuous bosonic operators verify the commutation relation $[\hat{a}_\zeta(\mathbf{k}),\hat{a}_{\zeta'}^\dagger(\mathbf{k}')] = \delta_{\zeta,\zeta'} \delta^{3}(\mathbf{k}-\mathbf{k}')$. Separating the frequency and
angular parts of the integral yields:
\begin{eqnarray}\label{Eq:champs}
\hat{\mathbf{E}}(\mathbf{r}) &=&  
\sum_{\zeta=1,2} \int {\omega^2 \text{d}\omega \over c^3(2\pi)^{3/2}}
\sqrt{\frac{\hbar \omega c^3}{2 \epsilon_0 \omega^2}}\nonumber \\
&&\int \text{d}^2\Omega \, e^{i\mathbf{k}\cdot\mathbf{r}}\mathbf{e}_\zeta(\theta,\phi) \hat{a}_\zeta(\omega, \theta,\phi) + \text{h.c.} \ , 
\end{eqnarray}
where we have made explicit the angular dependence of the polarization vectors and annihilation operators, and with $k=\omega/c$. We introduced $\hat{a}_\zeta(\omega, \theta,\phi) = \omega c^{-3/2} \hat{a}_\zeta(\mathbf{k})$, such that $[\hat{a}_\zeta(\omega, \theta,\phi),\hat{a}_{\zeta'}^\dagger(\omega', \theta',\phi')] = \delta_{\zeta,\zeta'} \delta(\omega - \omega')\delta(\Omega -\Omega')$.

Let us now introduce an orthonormal and complete basis set of functions on the unit sphere, 
i.e. functions of the angular variables $(\theta,\phi)$, 
$\{ f_{i,\zeta}(\theta,\phi)\}_{i\geq 1}$ for each polarization $\zeta$, fulfilling:
\begin{equation}
\int \text{d}^2\Omega \,   
f^*_{i,\zeta}(\theta,\phi) f_{j,\zeta}(\theta,\phi)  
= \delta_{i,j}
\end{equation}
An example of such a set is the spherical harmonics basis. 
The following unitary transformation between the plane wave basis (direction) and the new basis leads to
\begin{equation}\label{Eq:basis_a_A}
\hat{a}_\zeta(\omega, \theta,\phi)  = 
\sum_{i=1}^{\infty} f_{i,\zeta}(\theta,\phi)  \hat A_{i,\zeta}(\omega)
\end{equation}
where we have introduced the operators $\hat A_{i,\zeta}(\omega)$
that fulfill the commutation relations
$[ \hat{A}_{i,\zeta_1}(\omega), \hat{A}^\dagger_{j,\zeta_2}(\omega')] = \delta(\omega - \omega') \delta_{i,j} \delta_{\zeta_1,\zeta_2}$. The relation \eqref{Eq:basis_a_A} can
be inverted to give
\begin{equation}
\hat{A}_{i,\zeta}(\omega) = \int \text{d}^2\Omega \, f_{i,\zeta}^*(\theta,\phi) \hat{a}_\zeta(\omega,\theta,\phi) \ .
\end{equation}
Inserting Eq.~\eqref{Eq:basis_a_A} in Eq.~\eqref{Eq:champs} leads
to Eq.~\eqref{elec-expansion}:
\begin{equation}
   \hat{\mathbf{E}}(\mathbf{r}) =    \sum_{\zeta=1,2} \sum_{i=1}^{\infty} \int \text{d}\omega\sqrt{\frac{\hbar\omega^3}{16 \pi^3 \epsilon_0 c^3}}\,  \bm{u}_{i,\zeta}(\mathbf{r},\omega) \hat{A}_{i,\zeta}(\omega) + \text{h.c.} 
\end{equation}
where
\begin{equation}
     \bm{u}_{i,\zeta}(\mathbf{r},\omega) =  \int\text{d}^2\Omega \, \mathbf{e}_\zeta(\theta,\phi)f_{i,\zeta}(\theta,\phi) e^{i\frac{\omega}{c}\hat{\mathbf{k}}\cdot\mathbf{r}}
\end{equation}
are solutions of the Helmholtz equation with wavevector $k=\omega/c$ and in direction  $\bf \hat{k}$ (unit vector) set by $(\theta,\phi)$.

Finally, as we are interested in the nearly resonant coupling of the light to an atom with transition frequency $\omega_0$, we assume that the only frequencies of interest are centered around $\omega_0$ with a spread $\Delta\omega \ll \omega_0$ so that the $\sqrt{\omega^3}$ can be taken out of the integral. 

Furthermore, the spatial modes $\bm{u}_{i,\zeta}(\mathbf{r},\omega)$ still have an explicit dependence on $\omega$, which can be split into a phase and an amplitude dependence. 
We neglect the amplitude dependence with $\omega$ as it amounts to assuming that the amplitudes of the spatial modes  do not depend on $\omega$ in the regime of interest (that is, we assume that photons with slightly different wavelengths can propagate in the same free-space mode). This yields a coupling $\gamma_{i,\zeta}$ independent of $\omega$. 
The $\omega$-dependent phase of  $\bm{u}_{i,\zeta}(\mathbf{r},\omega)$ can be absorbed in the definition of $\hat A_{i,\zeta}$ to obtain Eq.~\eqref{general-int}. 
Finally, for a complete description, the free energy of the electric field $\hat H_\text{field} = \sum_{\zeta=1,2} \int \text{d}\mathbf{k}^3 \hbar\omega_{\mathbf{k}}\,\hat{a}_\zeta^\dagger(\mathbf{k})\hat{a}_\zeta(\mathbf{k})$  then becomes in the new basis
\begin{eqnarray}
    \hat{H}_\text{field} = \int\text{d}\omega\, \hbar\omega\sum_{i,\zeta}  \hat{A}_{i,\zeta}^\dagger(\omega)\hat{A}_{i,\zeta}(\omega).
\end{eqnarray}

\section{Total coupling of an atom} \label{apdx:total-coupling}

The decay rate $\Gamma_0$ of an atom is independent of the field expansion. 
As the coupling of an atom to a spatial mode $\bm{u}(\mathbf{r})$ represents the probability 
of emission of a photon in this electromagnetic mode ($\times\Gamma_0$), we expect the sum of all the couplings to be equal to $\Gamma_0$. 
This results from the completeness relation for each polarization, with $\Omega=(\theta,\phi)$:
\begin{eqnarray}
     \sum_{i=1}^{\infty} f_{i,\zeta}(\Omega)  f_{i,\zeta}^*(\Omega') = \delta(\Omega-\Omega') 
\end{eqnarray}
Multiplying by $\mathbf{p}\cdot\mathbf{e}_\zeta(\Omega)e^{i\mathbf{k}_\Omega\cdot\mathbf{r}}$ and $(\mathbf{p}\cdot\mathbf{e}_\zeta(\Omega')e^{i\mathbf{k}_{\Omega'}\cdot\mathbf{r}})^*$, integrating over all directions and summing over the two polarizations, we get:
\begin{eqnarray}
     \sum_{\zeta=1,2} \sum_{i=1}^{\infty} \left| \mathbf{p}\cdot \bm{u}_{i,\zeta}(\mathbf{r}) \right|^2  = \int \text{d}^2\Omega \sum_{\zeta=1,2} \left| \mathbf{p}\cdot\mathbf{e}_\zeta \right|^2 \nonumber\\
     = \int \text{d}^2\Omega \left[1 - |\mathbf{p}\cdot\hat{\mathbf{k}}|^2 \right] = \frac{8\pi}{3} 
\end{eqnarray}
This expression can be rewritten using the definition of the couplings $\gamma_{i,\zeta} = \frac{3\Gamma_0}{8\pi}\left|\mathbf{p}\cdot\bm{u}_{i,\zeta}(\mathbf{r}) \right|^2$, yielding the sum rule:
\begin{eqnarray} \label{total-coupling}
     \sum_{\zeta=1,2} \sum_{i=1}^{\infty} \gamma_{i,\zeta}  = \Gamma_0.
\end{eqnarray}

\section{Pattern and polarization of laser beams} \label{polar-beam}

In this Appendix we give the pattern function $f(\theta,\phi)$ and the polarization $\mathbf{e}(\theta,\phi)$ of a realistic laser beam, beyond the paraxial approximation. 

\begin{figure}
\centering
  \includegraphics[width=1\columnwidth]{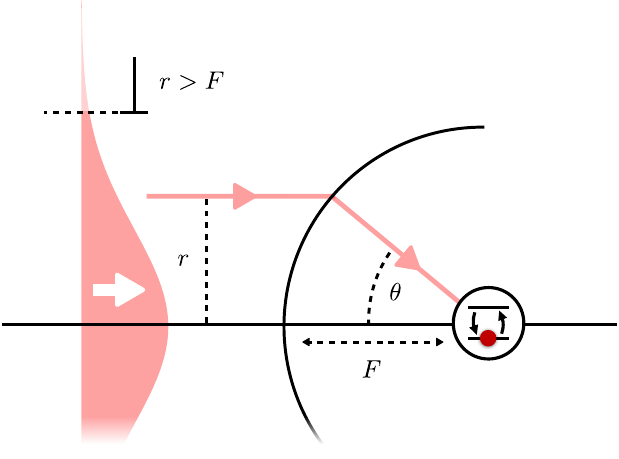}
  \caption{Schematics of the aplanatic optical system fulfilling Abbe's sine condition (see text). }
\label{Fig_Abbe}
\end{figure}

For the pattern, we 
assume a collimated Gaussian beam (waist $w_\text{in}$) $E_\text{L}(r)= E_0\, \text{exp}(-\frac{r^2}{w_\text{in}^2})$ incident on a high-NA optical system (focal distance $F$).
Reference~\cite{Kurtsiefer-theory} considers the case of a thin lens. 
Here instead we take an optical system fulfilling Abbe's sine condition that minimizes the aberrations. 
Defining $r = F\,\sin\theta$ and the angular aperture $\theta_0$ such that $\sin\theta_0 = w_\text{in}/F$ (see Fig.~\ref{Fig_Abbe}), the power $dP\propto |f_\text{L}(\theta,\phi)|^2 \text{d}^2\Omega$ flowing through a surface element is:
\begin{eqnarray}
    dP =\left| E_\text{L}(r) \right|^2 r\text{d}r \text{d}\phi & =&  \left| E_\text{L}(r)\right|^2 \text{sin}(\theta) \text{cos}(\theta)F^2 \text{d}\theta \text{d}\phi \nonumber \\ &=&
\left| E_\text{L}(r)\right|^2 \text{cos}(\theta)F^2 \text{d}^2\Omega \ . 
\end{eqnarray}
Therefore $f_\text{L}(\theta,\phi) = \frac{1}{\mathcal{N}_\text{Abbe}}\sqrt{\cos(\theta)}\, E_\text{L}\left(F \sin\theta\right)$, with  $\mathcal{N}_\text{Abbe} = \sqrt{\frac{\pi}{2}}\sin(\theta_0)\sqrt{1- \exp(-2/\sin^2\theta_0) }$.
However, Abbe's sine condition implies $r\leq F$, and a Gaussian profile will thus be clipped by the lens: this reduces 
the coupling by a factor $1- \exp(-2/\sin^2\theta_0)$, yielding an effective normalization $\mathcal{N}=\sqrt{\frac{\pi}{2}}\sin(\theta_0)$.

As for the polarization $\mathbf{e}(\theta,\phi)$, it must be perpendicular to $\hat{\mathbf{k}}(\theta,\phi)$. 
We thus first calculate the rotation matrix $R(\theta,\phi)$ that transforms the incident direction of the laser $\hat{\mathbf{k}}_0$ into $\hat{\mathbf{k}}(\theta,\phi)$, i.e.  $\hat{\mathbf{k}}(\theta,\phi)=R(\theta,\phi)\hat{\mathbf{k}}_0$. 
We then  apply it to the initial polarization of the incident beam to obtain $\mathbf{e}(\theta,\phi)$.

\section{Finite coupling of an atom to a laser beam } \label{apdx:mach-zender}

In this Appendix,  we demonstrate that an atom imperfectly coupled to a laser beam is equivalent to placing it inside an interferometer to which it is perfectly coupled, as discussed in Sec.~\ref{equivalence} and represented in Fig.~\ref{beamsplitter-equivalence}.

First, we show that  to entirely describe the interaction of the atom with the total electric field, one only needs to consider the spatial mode of interest (here the laser beam) and an additional spatial mode.
Let us take as our  mode of interest $\bm{f}(\theta,\phi) = \mathbf{e}(\theta,\phi)f(\theta,\phi)$ whose coupling to the atom $\Gamma_\text{1D}$ is computed using Eq.~\eqref{projection-pattern}. 
We can complete the basis by introducing an orthogonal mode:
\begin{eqnarray}
    \bm{g}(\theta,\phi) = \frac{ \mathbf{E}_\text{dip}(\theta,\phi) - \sqrt{\Gamma_\text{1D}/\Gamma_0}\bm{f}(\theta,\phi)}{\sqrt{1-\Gamma_\text{1D}/\Gamma_0}}
\end{eqnarray}
where $\mathbf{E}_\text{dip}(\theta,\phi)$ is defined in Sec.~\ref{sec:overlap}.
The coupling of the atom to that mode is $\Gamma_0 - \Gamma_\text{1D}$ using Eq.~\eqref{projection-pattern}, which implies that those two modes already satisfy the sum rule $\Gamma_\text{1D} + (\Gamma_0-\Gamma_\text{1D})=\Gamma_0$, and thus any other mode added to the basis will have a vanishing coupling.
In that basis, the SLH triple is then:
\begin{eqnarray}
   (S,\hat{\mathbf{L}},\hat{H}) &=& \left( I,
\begin{bmatrix}
\sqrt{\Gamma_\text{1D}}\hat{\sigma}^- \\
\sqrt{\Gamma_0 -\Gamma_\text{1D}}\hat{\sigma}^- \\
\end{bmatrix},
\hbar \omega_0 \hat{\sigma}^+ \hat{\sigma}^- \right)\ .
\end{eqnarray}

Let us now compute the SLH triple of the beamsplitter assembly represented in Fig.~\ref{beamsplitter-equivalence}, using the unitary transform $U$ of the first beamsplitter such that:
\begin{equation}
U^{-1}  =
\begin{bmatrix}
\sqrt{\frac{\Gamma_\text{1D}}{\Gamma_0}} &
-\sqrt{\frac{\Gamma_0-\Gamma_\text{1D}}{\Gamma_0}} \\
\sqrt{\frac{\Gamma_0-\Gamma_\text{1D}}{\Gamma_0}} &
\sqrt{\frac{\Gamma_\text{1D}}{\Gamma_0}}
\end{bmatrix}\ .
\end{equation}
The unitary transform of the second beamsplitter is $U^{-1}$.
The SLH series rule leads to the triple of the ensemble:
\begin{eqnarray}
   (S,\hat{\mathbf{L}},\hat{H}) &=& \left( U^{-1}U,U^{-1}
\begin{bmatrix}
\sqrt{\Gamma_0}\hat{\sigma}^- \\
0\\
\end{bmatrix},
\hbar \omega_0 \hat{\sigma}^+ \hat{\sigma}^- \right)\nonumber \\
&=& \left( I,
\begin{bmatrix}
\sqrt{\Gamma_\text{1D}}\hat{\sigma}^- \\
\sqrt{\Gamma_0 -\Gamma_\text{1D}}\hat{\sigma}^- \\
\end{bmatrix},
\hbar \omega_0 \hat{\sigma}^+ \hat{\sigma}^- \right)\ .
\end{eqnarray}
It is identical to the effective SLH triple of the atom and loss, hence the equivalence of Fig.~\ref{beamsplitter-equivalence}.

\section{Doubling the coupling} \label{apdx:doubling-coupling}

Here we derive the result presented in Sec.~\ref{double-coupling} on the doubling of the coupling of a beam to an atom using the setup represented in Fig.~\ref{combine-2-modes}(a). 
In the general case where $\Gamma_\text{L} \neq \Gamma_\text{R}$, the coupling to the mode propagating in or out of the beamsplitter (reflectivity $R$) is obtained from the SLH feedback reduction rule \cite{Combes2017}:
\begin{eqnarray}
    \hat{L} = \left(\cos\theta\sqrt{\Gamma_\text{L}}+ \sin\theta\, e^{i 2k_0 x_0}\sqrt{\Gamma_\text{R}} \right) \hat{\sigma}^-
\end{eqnarray}
where $\cos\theta = \sqrt{R}$ and $x_0$ is the axial position of the atom. The  beamsplitter yielding the largest coupling is such that:
$\cos\theta = \sqrt{\Gamma_\text{L}}/\sqrt{\Gamma_\text{L} + \Gamma_\text{R}}$
leading to 
$\hat{L} = \sqrt{\Gamma_\text{L} + \Gamma_\text{R}} \, \hat{\sigma}^-$ if $x_0=n\lambda/2$ where $n$ is an integer, meaning that the atom needs to be at an antinode of the standing wave formed by the left and right propagating modes.
This approach can be generalized to any number of orthogonal modes to enhance the coupling up to $\Gamma_0$.

\section{Different bases for the input and output modes} \label{apdx:any-spatial-modes}

In the main text, we considered situations where the input and output spatial mode bases are the same. 
However, this does not need to be the case as we show here. For this, we use the versatility of the SLH framework, and include a unitary transform (which could be realized in practice with an interferometer) changing the input spatial basis $\hat{A}_j(\omega)$ into an arbitrary new one $\hat{B}_j(\omega)$.

\begin{figure}
    \centering
    \includegraphics[width=\columnwidth]{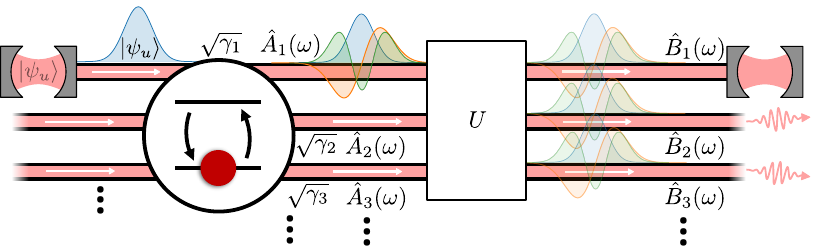}
    \caption{Schematic of the assembly required to perform the basis change described in App.~\ref{apdx:any-spatial-modes}. 
    Here, $\hat{A}_1(\omega)$ corresponds to the spatial mode $\bm{f}_{\hat{A}_1}(\theta,\phi)$ and $\hat{B}_1(\omega)$ corresponds to the spatial mode $\bm{f}_{\hat{B}_1}(\theta,\phi)$. }
    \label{fig:any-spatial-mode}
\end{figure}

The governing equations are obtained by writing the master equation for the SLH system represented in Fig.~\ref{fig:any-spatial-mode}.
The unitary matrix $U$ applies $\hat{B}_i(\omega)=\sum_{j=1}^\infty U_{ij}\hat{A}_j(\omega)$. 
Restricting ourselves to the two spatial modes $\hat{A}_1(\omega)$ and $\hat{B}_1(\omega)$ containing the cavities, the only relevant coefficient is $\alpha_{AB}\equiv U_{11}$, the overlap between the mode $\bm{f}_{\hat{A}_1}(\theta,\phi)$ and $\bm{f}_{\hat{B}_1}(\theta,\phi)$:
\begin{eqnarray}
    \alpha_{AB} = \int \text{d}^2\Omega \,  \bm{f}_{\hat{A}_1}(\theta,\phi)\cdot \bm{f}_{\hat{B}_1}^*(\theta,\phi).
\end{eqnarray}
The SLH series rule leads to:
\begin{eqnarray} 
    \frac{d\hat{\rho}}{dt} = -\frac{i}{\hbar}\left[\hat{H}(t),\hat{\rho} \right] + \mathcal{L}[\hat{L}_1(t)] \hat{\rho} \nonumber \\ + \mathcal{L}[\hat{L}_2(t)] \hat{\rho} + \mathcal{L}[\hat{L}_{\rm loss}(t)] \hat{\rho}
\end{eqnarray}
with 
\begin{eqnarray} \label{H-different-bases}
    \hat{H}(t) =  \frac{i\hbar}{2} \left(   \sqrt{\gamma_1}g_{u}(t)\hat{a}_{u}^\dagger \hat{\sigma}^- \right.& 
 \nonumber  \\ 
 + \sqrt{\gamma_2}  g_{v}^*(t) \hat{\sigma}^+ \hat{a}_{v} 
+ \alpha_{AB} g_{u}(t) g_{v}^*(t) &   \hat{a}_{u}^\dagger \hat{a}_{v} 
- \text{h.c.}  \Bigr)
\end{eqnarray}
and
\begin{eqnarray}
\hat{L}_1(t) &=& \sqrt{\gamma_2} \, \hat{\sigma}^- + \alpha_{AB}g_{u}^*(t) \hat{a}_{u} + g_{v}^*(t) \hat{a}_{v} \nonumber\\ 
\hat{L}_2(t) &=&\frac{\sqrt{\gamma_1} - \sqrt{\gamma_2}\alpha_{AB}^*}{\sqrt{1 - \left| \alpha_{AB}\right|^2}} \, \hat{\sigma}^- + \sqrt{1-\left| \alpha_{AB} \right|^2}g_{u}^*(t) \hat{a}_{u} \nonumber\\ 
\hat{L}_\text{loss} &=&  \sqrt{\Gamma_0-\gamma_2 - \frac{\left|\sqrt{\gamma_1} - \sqrt{\gamma_2}\alpha_{AB}^*\right|^2}{1 - \left| \alpha_{AB}\right|^2} } \,\hat{\sigma}^- \ .\nonumber
\end{eqnarray}
where $\gamma_1,\gamma_2$ is the coupling of the atom to spatial mode $\hat{A}_1$ and $\hat{B}_1$.

In Eq.~\eqref{H-different-bases} the interaction between the input and output cavities is thus reduced by a factor $\alpha_{AB}$. 
The jump operator $\hat{L}_1(t)$ now represents the total field emitted in the spatial mode $\bm{f}_{\hat{B}_1}(\theta,\phi)$, and $\hat{L}_2(t)$ in $\bm{f}_{\hat{A}_1}(\theta,\phi)$ minus the fraction of the field already considered in mode $\bm{f}_{\hat{B}_1}(\theta,\phi)$. 
Finally, $\hat{L}_\text{loss}$ is the field emitted in all the remaining modes.
This basis change in the output channel, involving the same number of modes, does not change the computational complexity of the problem.

\section{Rabi frequency} \label{apdx:correct-rabi}

In this last Appendix, we derive Eq.~\eqref{correct-rabi} giving the Rabi frequency used in the OBE to reproduce the dynamics of the atom driven by a laser beam in a coherent state. 

The dynamics is governed by the Hamiltonian~\eqref{hamiltonian-cavities}. It is not exactly equivalent  to that of the Jaynes-Cummings model, since the cavity $\hat{a}_{u_1}$ does not represent the \textit{traveling} pulse, but the \textit{initial} pulse. 
Thus it would not be correct to substitute $\hat{a}_{u_1}$ by $\alpha$ and claim that the Rabi frequency $\Omega$ is $\sqrt{\gamma_1} g_{u_1}(t)\alpha$. 
However, one can move to the frame of the traveling pulse, as explained in \cite{victor-molmer}. 
Doing so, the annihilation operator of the traveling pulse $\hat{a}_{u_1,\text{IP}}$ (Interaction Picture frame) appears explicitly in the Hamiltonian. 
In our case we perform a frame change on a {\it single} waveguide and obtain a Hamiltonian of the form: $\hat{H}(t) =i\hbar\sqrt{\gamma_1}u_1(t)\hat{a}_{u_1,\text{IP}}^\dagger \hat{\sigma}^- + \dots$, where $u_1(t)$ is the normalized pulse shape.
This allows us to identify the Rabi frequency for a coherent state as $\Omega = 2\sqrt{\gamma_1}u_1(t)\alpha$.
For a rectangular pulse of duration $\Delta t$,  $u_1(t)=1/\sqrt{\Delta t}$, and $\alpha = \sqrt{\langle \hat{N} \rangle}$, leading to Eq.~\eqref{correct-rabi}.

This equation also allows one to compute the coupling from any electric field $\mathbf{E}_\text{L}(\mathbf{r})$ and input power $P_0$ as Eq.~\eqref{correct-rabi} can be expressed as $\gamma_1(\mathbf{r}) = \frac{3\Gamma_0}{16\pi}\lambda^2 \epsilon_0c|\mathbf{p}\cdot \mathbf{E}_\text{L}(\mathbf{r})|^2/P_0$ as shown in Ref.~\cite{Kurtsiefer-theory} with $R_\text{sc} = 4\gamma_1(\mathbf{r})/\Gamma_0$. 

\bibliography{ref}

\end{document}